\pdfoutput=1
\documentclass[reprint,aps,prl,amsmath,amssymb,superscriptaddress,longbibliography,nobalancelastpage]{revtex4-2}

\usepackage[utf8]{inputenc}
\usepackage[T1]{fontenc}
\usepackage{color}
\usepackage{xcolor}
\usepackage{amsmath}
\usepackage{amsfonts}
\usepackage{amssymb}
\usepackage{amsthm}
\usepackage{bm}
\usepackage{graphicx}
\usepackage{float}
\usepackage{textcomp}
\usepackage{booktabs}
\usepackage{array}
\usepackage{multirow}
\usepackage[normalem]{ulem}
\makeatletter
\AtBeginDocument{\def\@caption@fignum@sep{. }}
\makeatother
\usepackage{braket}
\usepackage{hyperref}
\hypersetup{
  colorlinks = true,
  allcolors= blue,
}

\begin{document}

\title{Chiral magnons in altermagnetic Co-doped FeSb$_2$}

\author{Alex Moorhouse}
\thanks{These authors contributed equally to this work.}
\affiliation{Department of Applied Physics and Applied Mathematics, Columbia University, New York, US}
\author{Enrico Di Lucente}
\thanks{These authors contributed equally to this work.}
\affiliation{Department of Applied Physics and Applied Mathematics, Columbia University, New York, US}
\author{Michele Simoncelli}
\affiliation{Department of Applied Physics and Applied Mathematics, Columbia University, New York, US}

\date{\today}

\begin{abstract}
Altermagnets can host nondegenerate magnon modes of opposite chirality, combining the spin-polarized magnons of ferromagnets with the compensated magnetism of antiferromagnets, both key to spintronics.
Atomic-scale disorder in real materials—including point defects, structural distortions, and amorphization—can stabilize altermagnetic configurations while perturbing the magnon spectrum.
Here, we present a first-principles framework for predicting the chirality-resolved magnon spectral function in arbitrary materials beyond a mean-field treatment of disorder. 
Specifically, we derive a formula for magnon chirality in the rotated-frame approach for linear spin wave theory without any assumptions on the atomic structure, and combine it with our recently introduced paraunitary band-unfolding procedure.
For the 15\% Co-doped FeSb$_2$ candidate altermagnet, we find that the lowest-energy configuration exhibits d-wave magnon energy splitting up to 9.0~meV, and
a locally disordered configuration compatible with Luttinger ferrimagnetism [E. Di Lucente and M. Simoncelli, arXiv:2608.11089 (2026)], only $\sim$0.025~meV/atom higher in energy, retains a d-wave magnon texture with approximately half the energy splitting, indicating that alloying can stabilize magnetic configurations with altermagnetic magnon signatures in the absence of exact altermagnetic crystal symmetry.
\end{abstract} 

\maketitle

Altermagnets form a recently identified third class of collinear magnets, alongside ferromagnets and antiferromagnets \cite{smejkalEmergingResearchLandscape2022b}, where opposite-spin sublattices are interchanged using crystal rotations rather than pure translations or inversion, so that the degeneracy of electron and magnon bands may be broken \cite{smejkalConventionalFerromagnetismAntiferromagnetism2022a, smejkalChiralMagnonsAltermagnetic2023}. Their spin-polarized (chiral) magnons \cite{nambuObservationMagnonPolarization2020} are capable of carrying and generating spin currents \cite{maekawaSpinSpinCurrent2023a, kajiwaraTransmissionElectricalSignals2010a} while retaining advantages of conventional antiferromagnets such as terahertz operating frequencies \cite{kefferTheoryAntiferromagneticResonance1952}, vanishing stray fields and robustness against external fields \cite{baltzAntiferromagneticSpintronics2018, wadleyElectricalSwitchingAntiferromagnet2016}, and the stable propagation of coherent magnon wavepackets \cite{smejkalChiralMagnonsAltermagnetic2023}. These properties make altermagnets promising candidates for high-speed, high-density spintronic memories, in which efficient spin-splitting torques could drive read and write operations \cite{gonzalez-hernandezEfficientElectricalSpin2021, nakaPerovskiteSpinCurrent2021, baiEfficientSpintoChargeConversion2023, zhangElectricalManipulationSpin2025}, and for magnonic devices exploiting magnon spin Seebeck and spin Nernst effects \cite{cuiEfficientSpinSeebeck2023, weissenhoferAtomisticSpinDynamics2024a} and reduced Landau damping \cite{smejkalChiralMagnonsAltermagnetic2023}. 

However, experimental identification of altermagnetism in the large space of candidate materials \cite{smejkalConventionalFerromagnetismAntiferromagnetism2022a} is often challenging; in MnF$_2$, previously considered a prototypical antiferromagnet \cite{okazaki1964neutron, moranoAbsenceAltermagneticMagnon2025}, polarized neutron scattering revealed an altermagnetic contribution to the energy-split chiral magnon bands which is otherwise obscured by the dominant energy splitting effects of the magnetic dipole-dipole interaction \cite{doi:10.1126/science.aec2602}.
In proposed altermagnets, particularly those with debatable ground state, such as RuO$_2$ \cite{berlijn2017itinerant, zhu2019anomalous, kessler2024absence} magnons can provide a complementary experimental probe of magnetic order or its absence \cite{liuChiralSplitMagnon2024c, doi:10.1126/science.adv3196, mcclarty2025observing}. The degree of energy splitting indicates the strength of altermagnetic exchange anisotropy \cite{liuChiralSplitMagnon2024c,moranoAbsenceAltermagneticMagnon2025}, as in MnF$_2$ where the altermagnetic anisotropy in the exchange interactions was $\sim$10~$\mu$eV \cite{doi:10.1126/science.aec2602}. 

Doping, alloying, and strain are possible routes to stabilizing altermagnetic states \cite{smolyanyuk2024fragility,mavani2026conditions,mazinPredictionUnconventionalMagnetism2021,lucenteCompetitionLocalMagnetic2026}, and even when dopants break strict altermagnetic symmetry, an altermagnetic-like spin-splitting of the electron bands may still be observed \cite{lucenteCompetitionLocalMagnetic2026,devaraj2026unlocking}. More generally, nonrelativistic spin splitting in spin-compensated systems is not exclusive to altermagnets and can also arise in compensated ferrimagnets or magnetically disordered configurations lacking symmetries that enforce spin degeneracy \cite{vanleuken1995half,yuan2024nonrelativistic,ali2026fully,di2026spin}.

FeSb$_2$ is a strongly correlated narrow-gap semiconductor \cite{petrovicKondoInsulatorDescription2005} without static long-range magnetic order \cite{zaliznyakAbsenceLocalizedspinMagnetism2011} whose magnetic energy landscape is highly sensitive to strain \cite{davoudiniyaStrainstabilizedAltermagnetismConductivity2026} and electron or hole doping, with metallic \cite{hu2006anisotropy}, weakly ferromagnetic \cite{hu2006anisotropy, hu2007weak}, or antiferromagnetic \cite{hu2007anisotropy} states stabilized at different doping concentrations. 
Experiments suggest that $\text{Co}_{0.15}\text{Fe}_{0.85}\text{Sb}_{2}$ is compatible with altermagnetism \cite{royNarrowgapSemiconductorMetallic2026}, while magnetic order in $\text{Cr}_{0.15}\text{Fe}_{0.85}\text{Sb}_{2}$ is short-ranged only \cite{shawonExperimentalInvestigationAltermagnetic2026}. Density functional theory (DFT) calculations within the virtual crystal approximation (VCA) have not simultaneously reproduced both observations \cite{mazinPredictionUnconventionalMagnetism2021}; therefore, in a previous work, we addressed the discrepancy using explicitly doped supercells to go beyond the VCA \cite{lucenteCompetitionLocalMagnetic2026} and by incorporating a self-consistent, first-principles Hubbard correction (DFT+$U$). This identified an altermagnetic (AM) lowest-energy configuration for $\text{Co}_{0.15}\text{Fe}_{0.85}\text{Sb}_{2}$ and a locally disordered spin-compensated (LDSC) second-lowest-energy configuration lying only $\sim$3~meV per 120-atom cell higher in energy with near-identical electron bandstructure signature \cite{lucenteCompetitionLocalMagnetic2026}.

In this Letter, we develop a general workflow to predict the chirality-resolved magnon spectral function of disordered materials from linear spin wave theory (LSWT) using our recently introduced paraunitary band unfolding procedure \cite{moorhouse2026magnons}. We derive the magnon chirality operator by considering the expectation value of the precession of a spin within rotated-frame LSWT for arbitrary magnetic structures, elucidating its relevant mathematical properties and using it to define the chirality-resolved magnon spectral function from the unfolded bands. We calculate the exchange interactions of the AM and LDSC states of $\text{Co}_{0.15}\text{Fe}_{0.85}\text{Sb}_{2}$ from DFT+$U$ simulations, capturing effects due to the explicit local environments of dopant atoms, from which we then predict and compare the first-principles magnon spectral function of $\text{Co}_{0.15}\text{Fe}_{0.85}\text{Sb}_{2}$ in its lowest-energy states. Finally, we introduce a scheme to isolate individual contributions to the chiral energy splitting, which reveals the importance of, and competition between, longer-range exchange interactions in this metallic altermagnet. The robustness of the d-wave energy splitting against broken altermagnetic crystallographic symmetry suggests a viable route to stabilizing altermagnetic magnons in real systems.

\begin{figure}[t]
  \includegraphics[width=\columnwidth]{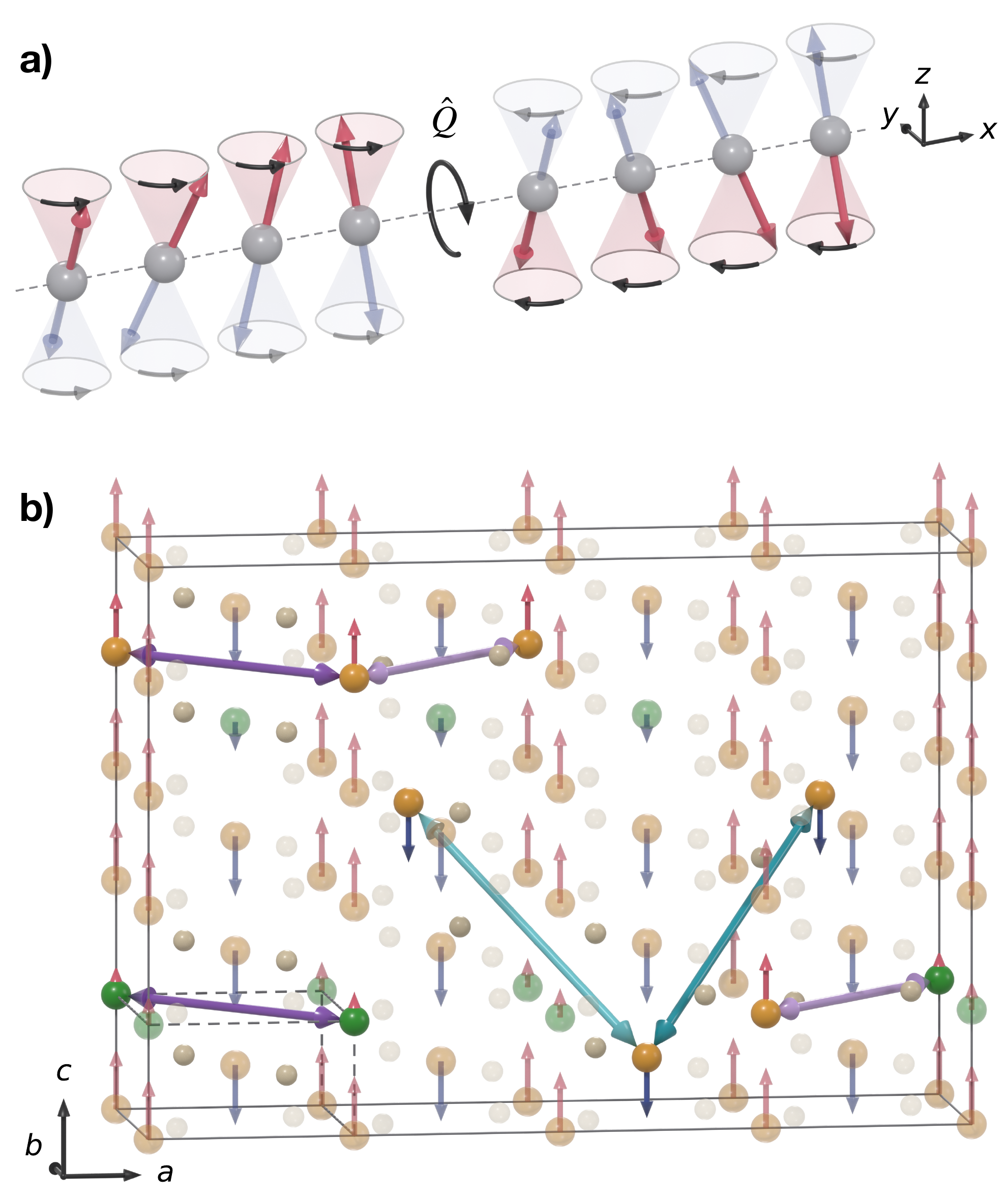}
  \caption{Magnon chirality and (alter)magnetic exchanges in $\text{Co}_{0.15}\text{Fe}_{0.85}\text{Sb}_{2}$. (a)~Classical spin wave with magnetic moments (red, inversion in blue for visualization) which, after rotation $\hat{Q}$ by $\pi$, have opposite precession direction. (b)~$4\times1\times5$ supercell of $\text{Co}_{0.15}\text{Fe}_{0.85}\text{Sb}_{2}$, with Fe (orange), Co (green), and Sb (beige) atoms and primitive cell (dashed box). Arrows on atoms show magnetic moments, double-headed arrows between atoms represent $J_{10}$ (purple) and $J_{18}$ (cyan) exchange interactions, which give the largest contribution to the altermagnetic magnon energy splitting.
  \label{fig:schematic}}
\end{figure}

\textit{Magnon chirality in rotated-frame LSWT} -- The classical counterpart of a magnon is a spin wave with magnetic moments precessing about their equilibrium directions \cite{rezende2019introduction, consoli2025sun}, and the handedness (i.e., direction) of this precession with respect to a fixed global axis defines the spin wave's chirality $\chi$ (see Eq.~(\ref{eq:chirality}) below), which can be resolved by polarized neutron scattering \cite{nambuObservationMagnonPolarization2020}. 
To derive a general measure of magnon chirality within rotated-frame LSWT, we extract the precession direction of a spin due to a general magnon state accounting for the paraunitary algebra which follows from the bosonic Bogoliubov--de Gennes Hamiltonian \cite{tothLinearSpinWave2015a,colpaDiagonalizationQuadraticBoson1978,tesfayeQuantumGeometryBosonic2025a}. 

At wavevector $\mathbf{k}$ in reciprocal space, the rotated-frame LSWT Hamiltonian $\hat{H}(\mathbf{k}){=}1/2\sum_{\eta}\sum_{\nu} E_{\nu\eta}(\mathbf{k})\hat{\beta}^\dag_{\mathbf{k}\nu\eta}\hat{\beta}_{\mathbf{k}\nu\eta}$ with mode index $\nu$ and $\eta=\pm$ denoting the `particle' ($\hat{\beta}^\dag_{\mathbf{k}}\hat{\beta}_{\mathbf{k}}$) and `hole' ($\hat{\beta}_{-\mathbf{k}}\hat{\beta}^\dag_{-\mathbf{k}}$) sectors, where the terminology follows from an analogy with the fermionic Bogoliubov--de Gennes Hamiltonian \cite{tesfayeQuantumGeometryBosonic2025a}. Ensuring that the Hamiltonian is Hermitian requires symmetrizing it in $\pm\mathbf{k}$, enforcing the \textit{constraint} $E_{\nu-}(\mathbf{k}) = E_{\nu+}(-\mathbf{k})$; in contrast to the particle-hole \textit{symmetry} of the fermionic Bogoliubov--de Gennes Hamiltonian, both the $\eta=\pm1$ terms create positive-energy magnon excitations \cite{lein2019kreinschrodinger}. The eigenvectors of the LSWT Hamiltonian $(\mathcal{T}_{\mathbf{k}\nu\eta})_{b\eta'}$ are paraunitary \cite{colpaDiagonalizationQuadraticBoson1978} and relate the original Holstein--Primakoff operators $\hat{b}_{\mathbf{k}b\eta'}$ to the magnon operators $\hat{\beta}_{\mathbf{k}\nu\eta}=\sum_{b\eta'}(\mathcal{T}_{\mathbf{k}\nu\eta})_{b\eta'} \hat{b}_{\mathbf{k}b\eta'}$.

A magnon number state $\ket{n_{\mathbf{k}\nu\eta}}=(\hat{\beta}^\dag_{\mathbf{k}\nu\eta})^n/\sqrt{n!}\ket{0}$ has zero expectation value for the transverse spin angular momentum components. However, for a general state it can be shown (see Appendix~\ref{sec:precession}) that the expectation value of the transverse spin, describing precession, on a particular site has contributions whose time-dependence is determined by the product $\eta\eta'$. It is common to demonstrate magnon precession using a coherent magnon state, which reproduces the dynamics described by the classical linearized Landau--Lifshitz equation \cite{rezende2019introduction, consoli2025sun}.

In rotated-frame LSWT \cite{tothLinearSpinWave2015a}, the second-quantization of spin raising and lowering operators (via a Holstein--Primakoff transformation \cite{holsteinFieldDependenceIntrinsic1940}) is performed in a ferromagnetic reference state, which is then rotated onto the true equilibrium spin configuration. For a collinear magnet where the spin $\mathbf{S}_b$ of atom $b$ lies along $s_b\mathbf{z}$ ($s_b=\pm1$), the frame of any $s_b=-1$ atoms is rotated through $\pi$ radians; by rotating the transverse spin components about some axis in their plane, the two spin raising and lowering operators are exchanged, thus reversing the handedness of precession about the quantization axis, as shown in Fig.~\ref{fig:schematic}(a). 

Therefore, the net chirality
\begin{equation}
\chi_{\mathbf{k}\nu\eta}=\frac{\sum_b \sum_{\eta'} s_b \eta \eta' |(\mathcal{T}_{\mathbf{k}\nu\eta})_{b\eta'}|^2}{\sum_b \sum_{\eta'} |(\mathcal{T}_{\mathbf{k}\nu\eta})_{b\eta'}|^2},
\label{eq:chirality}
\end{equation}
is the sum, weighted by magnon amplitude, of contributions incorporating $\eta \eta'$, describing the sector-dependence of precession, and $s_b$, due to rotated frames; we adopt the convention of $\chi_{\mathbf{k}\nu\eta}=1$ for precession in the ferromagnet. Magnon precession may be compared with spin polarization, that is the $\Delta S^z_{\mathbf{k}\nu\eta} = - \sum_b \sum_{\eta'} s_b |(\mathcal{T}_{\mathbf{k}\nu\eta})_{b\eta'}|^2$ induced by the creation of a magnon \cite{aoyama2026tripleq}. If the system is U(1) symmetric about the quantization axis, $\hat{S}^z$ commutes with the Hamiltonian and shares its eigenstates; this quantizes $\Delta S^z_{\mathbf{k}\nu\eta}$ to $\pm1$, in which case $\chi_{\mathbf{k}\nu\eta} = - \Delta S^z_{\mathbf{k}\nu\eta}$ (see Appendix~\ref{sec:quantization}). Mathematically, this means that the LSWT Hamiltonian can be made block-diagonal, with a $\chi=+1$ and a $\chi=-1$ block \cite{hoyerAltermagneticSplittingMagnons2025, consoli2025sun}. The chirality is no longer quantized when the U(1) symmetry is broken \cite{cheng2016spin}, which allows the magnetic moments to precess elliptically \cite{rezende2019introduction}, and spin polarization and magnon chirality no longer agree in general.

Finally, we combine Eq.~\eqref{eq:chirality} with our paraunitary band unfolding procedure \cite{moorhouse2026magnons} to define
\begin{equation}
  A_\pm(\mathbf{k},E)=\sum_{\nu}\,W_{\mathbf{K}\nu}(\mathbf{G})\,\delta\bigl(E-E_\nu(\mathbf{K})\bigr) \frac{1\pm\chi_{\mathbf{k}\nu+}}{2},
  \label{eq:chiral_spectral}
\end{equation}
where $\mathbf{k}=\mathbf{G}+\mathbf{K}$ decomposes a primitive-cell wavevector into a supercell reciprocal lattice vector $\mathbf{G}$ and a remainder $\mathbf{K}$, $W_{\mathbf{K}\nu}(\mathbf{G})$ are the paraunitary unfolding weights and, when U(1) holds, $(1\pm\chi_{\mathbf{k}\nu\eta})/2 = \delta_{\pm,\chi_{\mathbf{k}\nu\eta}}$. 
The sum $A_+(\mathbf{k},E)+A_-(\mathbf{k},E)$ recovers the unpolarized magnon spectral function of a disordered system in the Brillouin zone of its pristine primitive cell, and the difference $A_+(\mathbf{k},E)-A_-(\mathbf{k},E)$ quantifies its net chirality over $(\mathbf{k}, E)$ space.

\textit{Explicitly doped FeSb$_2$ supercells} -- In FeSb$_2$, the two iron sublattices are related only by a simultaneous twofold rotation and $(1/2,1/2,1/2)$ fractional translation, which means that opposite-chirality magnon modes are not necessarily degenerate as they would be if a pure translation or inversion interchanged the sublattices. Its lack of longer-range magnetic order is perhaps due to altermagnetic and antiferromagnetic phases of similar energies \cite{royNarrowgapSemiconductorMetallic2026}, permitting thermal disorder and precluding well-defined magnons, which may be addressed by altering the energy landscape through doping \cite{mazinPredictionUnconventionalMagnetism2021, royNarrowgapSemiconductorMetallic2026}.

The ground state of $\text{Co}_{0.15}\text{Fe}_{0.85}\text{Sb}_{2}$ within the VCA using the VCA-obtained self-consistent Hubbard $U$ is weakly ferrimagnetic \cite{lucenteCompetitionLocalMagnetic2026}, and to reproduce the altermagnetic ground state consistent with experiment \cite{royNarrowgapSemiconductorMetallic2026} required an explicit spatial description of doping \cite{lucenteCompetitionLocalMagnetic2026}. To quantitatively assess chiral magnon energy splitting in the AM state, a supercell of at least 120 atoms is required to explicitly accommodate $15\%$ doping, within which there are 342 unique dopant arrangements which retain altermagnetic symmetries \cite{lucenteCompetitionLocalMagnetic2026}; the lowest-energy AM state was identified in Ref.~\cite{lucenteCompetitionLocalMagnetic2026}, and the surrounding manifold of other crystallographic AM and LDSC states was sampled through chemical swaps.

Previous studies either omitted the Hubbard-$U$ correction \cite{mazinPredictionUnconventionalMagnetism2021} or used an empirical value \cite{phillipsElectronicStructureAltermagnet2025}. Since the Hubbard parameter $U$ affects the orbital occupations and thus the magnetic moments, we employ the first-principles value $U\approx5$~eV, determined self-consistently within the VCA using density-functional perturbation theory \cite{lucenteCompetitionLocalMagnetic2026}. Exchange interactions are computed with the Liechtenstein--Katsnelson--Antropov--Gubanov (LKAG) approach \cite{liechtenstein1987local} using the \texttt{TB2J} \cite{heTB2JPythonPackage2021a} and \texttt{Wannier90} \cite{pizzi2020wannier90} software packages, since the rigid spin approximation (in which exchange interaction values are independent of the spin configuration) is not generally satisfied in metals. Magnon spectra are then computed in the supercell using our \texttt{Magnon} software \cite{moorhouse2026magnons} and unfolded to obtain the chiral spectral function from Eq.~\eqref{eq:chiral_spectral}.

\begin{figure*}[t]
  \includegraphics[width=\textwidth]{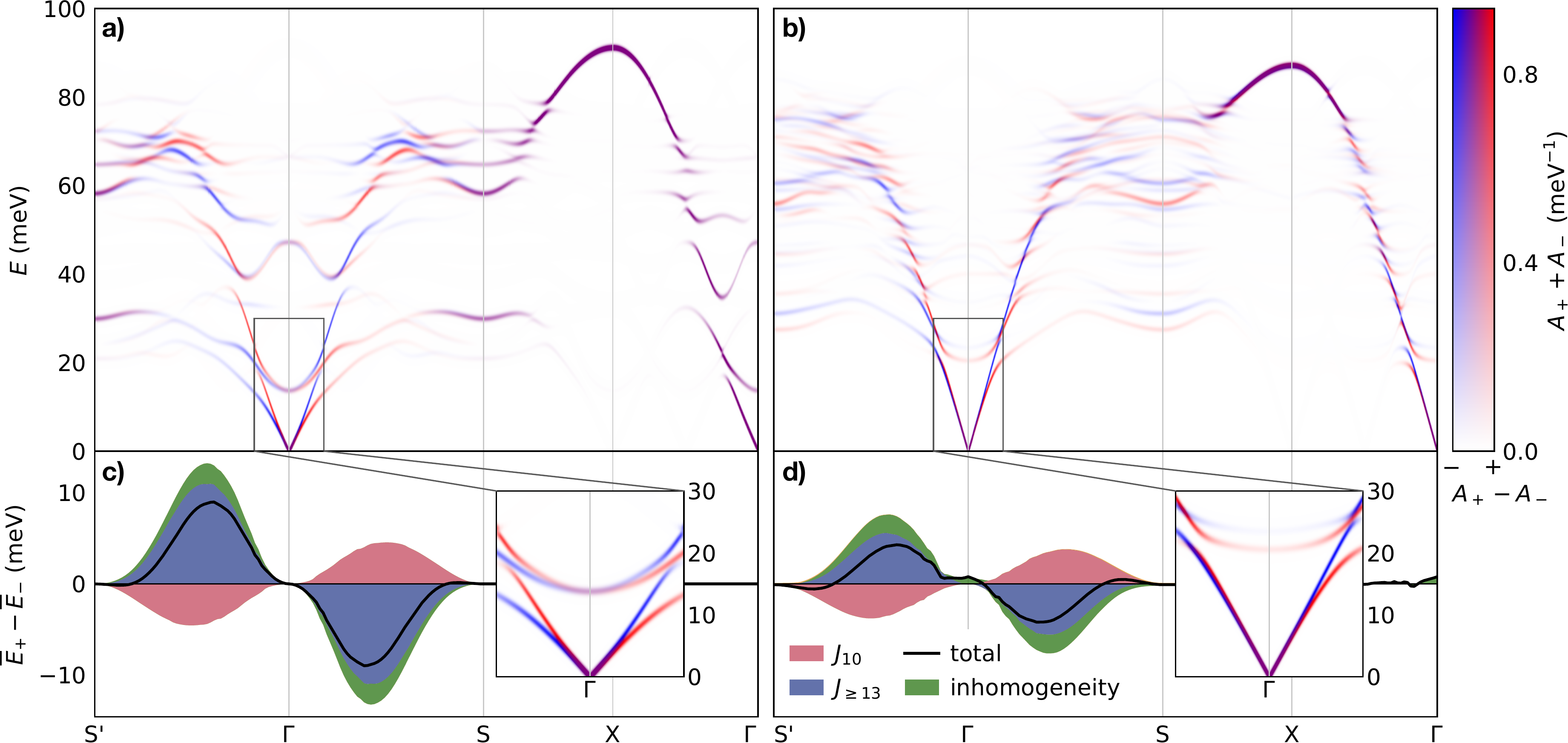}
\caption{
  Chiral magnon spectral functions of $\text{Co}_{0.15}\text{Fe}_{0.85}\text{Sb}_{2}$ in the Brillouin zone of the $\text{FeSb}_2$ primitive cell for (a) the AM lowest-energy state and (b) second-lowest-energy LDSC state. Saturation shows total spectral weight $A_++A_-$ and color the net chirality $A_+-A_-$.
  Insets show enlarged views around $\Gamma$ in the interval $[0,30]$ meV. (c,d) Chiral energy splitting $\bar{E}_+-\bar{E}_-$ (black line) and its contributions from the directional dependence of $J_{\geq13}$ (blue) and $J_{10}$ (pink) and from translation-symmetry breaking by the dopants (green), corresponding to panels (a) and (b), respectively. The splitting is exactly consistent with altermagnetic d-wave symmetry in the AM, and approximately consistent in the LDSC configuration (despite the absence of altermagnetic crystallographic symmetry).
  \label{fig:spectra}
}
\end{figure*}

\textit{Chirality-resolved magnon spectra} -- To quantify the possible altermagnetic signature of nondegenerate chiral magnons in $\text{Co}_{0.15}\text{Fe}_{0.85}\text{Sb}_{2}$, we obtained the chiral magnon spectral functions of both the AM and LDSC states in Figure~\ref{fig:spectra}(a,b). Since the unfolded bands are mode-resolved, for visualization purposes, the spectral function is convolved with Gaussian smearing with $1$~meV full width at half maximum; this is chosen to be much smaller than the typical band separation, providing interpolation over a finer resolution. In both states, the altermagnetic symmetry lifts the degeneracy of opposite-chirality modes, and the insets emphasize that the energy ordering of the two chiralities is reversed along $\Gamma$--S versus $\Gamma$--S$'$, which is a d-wave symmetry; even in the LDSC configuration, with a small deviation from crystallographic altermagnetism, this d-wave symmetry is observed. We introduced a measure to quantify the energy splitting in doped and disordered altermagnets, using the mode-resolved unfolded spectrum: we compute a spectral-weight-biased average energy, $\bar{E}_\pm(\mathbf{k})=\int E\,A_\pm(\mathbf{k},E)\,dE\big/\!\int A_\pm(\mathbf{k},E)\,dE$, and take the difference $\bar{E}_+-\bar{E}_-$. The AM state shows the clear $d$-wave sign pattern, which the LDSC state approximately retains with a maximum energy splitting around half that of the AM and additional non-d-wave splitting close to $\Gamma$.

The AM supercell has space group $Pmn2_1$ \cite{lucenteCompetitionLocalMagnetic2026} which enforces degeneracy on the $k_x=0$ and $k_y=0$ planes and at the zone boundary, so that in Figure~\ref{fig:spectra}(c) $\bar{E}_+-\bar{E}_-=0$ along $\Gamma$--X and S--X. The single Fe--Co swap in the LDSC breaks these symmetries, permitting the nonzero splitting around $\Gamma$ and along X--$\Gamma$ in Figure~\ref{fig:spectra}(d). As can be seen in the insets, the reduced symmetry also allows anisotropy along $\Gamma$--S and $\Gamma$--S$'$ in the energies, not solely in the chirality as for the AM configuration. To decompose the net splitting into contributions from specific direction-dependent exchange interactions, ferrimagnetic-like sublattice inequivalence and chemical disorder, we recomputed the energy splitting with combinations of these factors removed, and the variation allows us to quantitatively infer the splitting contribution from each source as well as higher-order contributions from multiple co-existing sources. Since both states are spin-compensated, the ferrimagnetic-like contribution is negligible in both configurations, while the peak contribution from translation-symmetry breaking is of similar magnitude in both states. The dominant source of the energy splitting is from longer-range altermagnetic exchange interactions $J_{\geq13}$ ($J_{18}$, in cyan in Figure~\ref{fig:schematic}(b), contributes $\sim70$--$90\%$), of which $40\%$ ($60\%$) is cancelled in the AM (LDSC) state by the shortest altermagnetic exchange $J_{10}$ (purple in Figure~\ref{fig:schematic}(b)). Thus, it is important to consider longer-range exchange interactions (i.e., those beyond the first with altermagnetic anisotropy) and their potentially conflicting effects. We note that the $\mathbf{k}$-dependence of the energy splitting from each interaction depends on the direction of the interaction vectors, which results in the maxima of the $J_{10}$ and $J_{\geq13}$ contributions being at different $\mathbf{k}$; this means that the functional form of the energy splitting can be a complex superposition of d-wave terms when multiple interactions have non-negligible altermagnetic anisotropy. We also note that including too few shells can yield exchange interactions with a higher symmetry than the full lattice, which can mask the altermagnetic splitting \cite{gohlkeSpuriousSymmetryEnhancement2023a}.

\begin{figure}[t]
  \includegraphics[width=0.90\columnwidth]{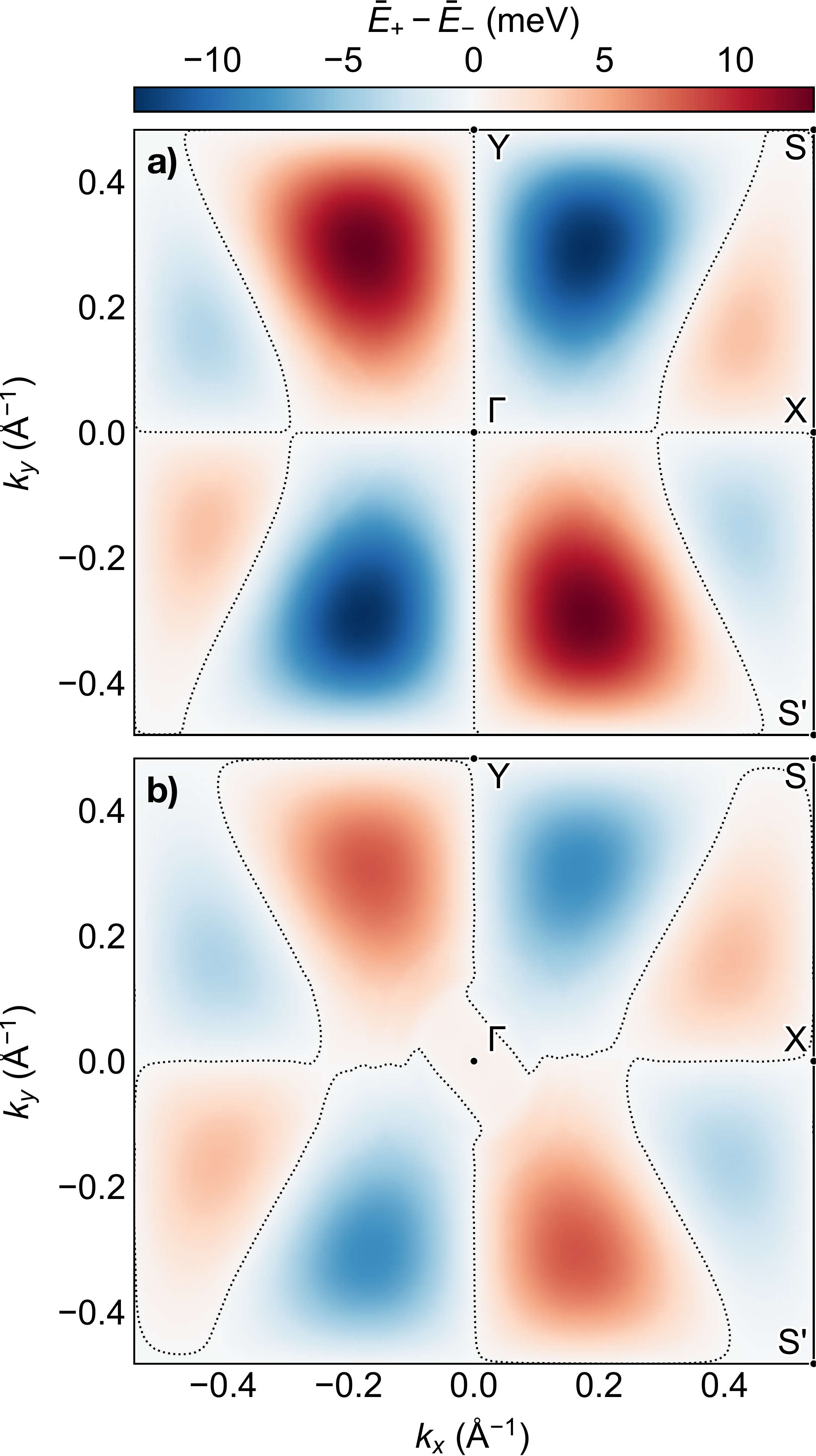}
  \caption{Magnon energy splitting $\bar{E}_+-\bar{E}_-$ of $\text{Co}_{0.15}\text{Fe}_{0.85}\text{Sb}_{2}$ in the $k_z=0$ plane  for (a) AM and (b) LDSC configurations. Dotted lines show zero-splitting contours.}
  \label{fig:texture}
\end{figure}

Figure~\ref{fig:texture} shows the chiral energy splitting $\bar{E}_+-\bar{E}_-$ in the $k_z=0$ plane. In the AM state, the splitting has a $d$-wave texture, with nodal lines along $k_x=0$ and $k_y=0$ and sign reversal between quadrants related by the mirror operations $k_x\to-k_x$ and $k_y\to-k_y$. The LDSC state has the same qualitative texture as the AM, but with a weaker peak splitting across the entire plane and a lifted degeneracy at $\Gamma$. These results include exchange interactions up to the 106th shell, a distance of 20.9~\AA. 

\textit{Conclusions} -- We derived a general expression for magnon chirality in rotated-frame linear spin wave theory without any assumption on the structure, and used our paraunitary band unfolding procedure \cite{moorhouse2026magnons} to obtain the chirality-resolved magnon spectral function, allowing us to simulate magnons in disordered altermagnetic configurations such as those stabilized through alloying. Following our systematic exploration of the magnetic energy landscape of $\text{Co}_{0.15}\text{Fe}_{0.85}\text{Sb}_{2}$ in Ref.~\cite{lucenteCompetitionLocalMagnetic2026}, we computed exchange interactions in explicit supercells using DFT+$U$ with a self-consistently determined Hubbard $U$ value \cite{lucenteCompetitionLocalMagnetic2026}, and predicted the chiral magnon spectral functions of both the AM lowest-energy state and the LDSC state closest in energy, related to the former by a single Fe--Co swap. The AM magnons exhibit a clear altermagnetic energy splitting of 9.0~meV, which is detectable within experimental resolution \cite{smejkalChiralMagnonsAltermagnetic2023}. Magnons in the LDSC configuration show the same qualitative behavior, with an energy splitting around half as large, but the lowered crystal symmetry of the LDSC lifts additional degeneracies which could be probed by measuring the chiral populations of the magnon modes via polarized neutrons \cite{mcclarty2025observing, doi:10.1126/science.aec2602}; specifically, opposite-chirality magnons are not degenerate at $\Gamma$ and are not exactly related by the symmetry operation which exchanges sublattices.
Our calculations found that different altermagnetic exchange interactions can have competing effects on energy splitting, with interactions up to $18.3$~\AA{} affecting the splitting by $5\%$ or more, demonstrating the importance of including distant interaction shells. In a real $\text{Co}_{0.15}\text{Fe}_{0.85}\text{Sb}_{2}$ sample, the random distribution of dopants in the bulk means that the magnon spectral function samples an ensemble of idealized supercells, and our results indicate that the energy splitting of chiral magnons within this ensemble could sustain an intrinsic altermagnetic signature even without exact altermagnetic crystallographic symmetry. Overall, our work provides a magnon signature whose experimental investigation could clarify the complex magnetic energy landscape of doped FeSb$_2$. The workflow we introduce extends the calculation of chiral magnon spectra to arbitrary disordered and alloyed materials.

\textit{Acknowledgments} -- This material is based upon work supported by the NSF MRSEC program through Columbia in the Center for Advanced Electronic Materials (DMR-2614607). We acknowledge computing resources from Columbia University's Shared Research Computing Facility.

\bibliography{references}

\textit{Data availability} -- The data that support the findings of this article, including the DFT+$U$ inputs and outputs, the exchange interactions and the chirality-resolved magnon spectral functions, will be made openly available at the time of publication.

\textit{Code availability} -- The calculation of magnon chirality and chiral spectral function will be included in an upcoming release of the \texttt{Magnon} package. DFT+$U$ calculations were performed with \texttt{Quantum ESPRESSO} \cite{giannozziQUANTUMESPRESSOModular2009, giannozziAdvancedCapabilitiesMaterials2017}, and exchange interactions were computed with \texttt{Wannier90} \cite{pizzi2020wannier90} and \texttt{TB2J} \cite{heTB2JPythonPackage2021a}.

\section*{End Matter}

\appendix
\setcounter{secnumdepth}{1}

\section{Spin precession in LSWT}
\label{sec:precession}

We can follow a precessing spin in its local frame by tracking the real and imaginary parts of the expectation value \cite{rezende2019introduction, consoli2025sun}
\begin{equation}
\label{eq:complex_prec_number}
\begin{split}
  z_{\mathbf{r}b}&=\braket{\hat{S}^x_{\mathbf{r}b}}+i\braket{\hat{S}^y_{\mathbf{r}b}}\\
  &=\braket{\hat{S}^+_{\mathbf{r}b}}\approx\sqrt{\frac{2S_b}{\mathcal{N}_{\mathrm{c}}}}\sum_{\mathbf{k}}\braket{\hat{b}_{\mathbf{k}b+}}e^{i\mathbf{k}\cdot(\mathbf{r}+\bm{\tau}_b)}\\
  &=\frac{1}{2}\sqrt{\frac{2S_b}{\mathcal{N}_{\mathrm{c}}}}\sum_{\mathbf{k}}\Bigl[\braket{\hat{b}_{\mathbf{k}b+}}e^{i\mathbf{k}\cdot(\mathbf{r}+\bm{\tau}_b)}\\
  &\qquad+\braket{(\hat{b}_{\mathbf{k}b-})^\dagger}e^{-i\mathbf{k}\cdot(\mathbf{r}+\bm{\tau}_b)}\Bigr],
\end{split}
\end{equation}
from the Holstein--Primakoff transformation \cite{holsteinFieldDependenceIntrinsic1940} and the Fourier transform $\hat{b}_{\mathbf{r}b}=\mathcal{N}_{\mathrm{c}}^{-1/2}\sum_{\mathbf{k}}\hat{b}_{\mathbf{k}b}\,e^{i\mathbf{k}\cdot(\mathbf{r}+\bm{\tau}_b)}$ \cite{moorhouse2026magnons}, where $S_{b}$ is the spin magnitude on atom $b$, $\bm{\tau}_b$ is its position in the cell at lattice vector $\mathbf{r}$, and $\mathcal{N}_{\mathrm{c}}$ is the number of cells. The particle and hole components of the Holstein--Primakoff operators in the main text are $\hat{b}_{\mathbf{k}b+}\equiv\hat{b}_{\mathbf{k}b}$ and $\hat{b}_{\mathbf{k}b-}\equiv\hat{b}^\dagger_{-\mathbf{k}b}$. In going from the second to the final step, we used the symmetry of the sum in $\pm\mathbf{k}$ and $\hat{b}_{-\mathbf{k}b+}=\bigl(\hat{b}_{\mathbf{k}b-}\bigr)^\dagger$. Since precession is a dynamical quantity, and $z_{\mathbf{r}b}$ is linear in the magnon amplitudes $\braket{\hat{\beta}_{\mathbf{k}\nu\eta}}$, we consider without loss of generality the time-dependent, general single-mode magnon state
\begin{equation}
\label{eq:state}
\begin{split}
  \ket{\Psi_{\mathbf{k}'\nu'+}(t)}&=\sum_n c_n e^{-i\hat{H}t/\hbar} \ket{n_{\mathbf{k}'\nu'+}}\\
  &=\sum_n c_n e^{-inE_{\nu'+}(\mathbf{k}')t/\hbar} \ket{n_{\mathbf{k}'\nu'+}},
\end{split}
\end{equation}
where $\hat{H} = \sum_{\mathbf{k}} \hat{H}(\mathbf{k})$. To compute $z_{\mathbf{r}b}$ using the final line of Eq.~(\ref{eq:complex_prec_number}), we use the inverse transformation from Ref.~\cite{colpaDiagonalizationQuadraticBoson1978},
\begin{equation}
  \hat{b}_{\mathbf{k}b\eta'}=\sum_{\nu\eta}\eta\eta'(\overline{\mathcal{T}_{\mathbf{k}\nu\eta}})_{b\eta'}\,\hat{\beta}_{\mathbf{k}\nu\eta},
\end{equation}
together with the fact that
\begin{equation}
\begin{split}
  \braket{\hat{\beta}_{\mathbf{k}\nu\eta}}(t)&=\braket{\Psi_{\mathbf{k}'\nu'+}(t)|\hat{\beta}_{\mathbf{k}\nu\eta}|\Psi_{\mathbf{k}'\nu'+}(t)}\\
  &=\alpha_{\mathbf{k}\nu\eta}\,e^{-i\eta E_{\nu\eta}(\mathbf{k})t/\hbar},
\end{split}
\end{equation}
where the coefficients $\alpha_{\mathbf{k}\nu\eta}\equiv\braket{\hat{\beta}_{\mathbf{k}\nu\eta}}(0)$ vanish except for the occupied mode, $\alpha_{\mathbf{k}'\nu'+}=\sum_{n\geq1}\sqrt{n}\,\overline{c_{n-1}}\,c_n$, and its hole partner, $\alpha_{-\mathbf{k}'\nu'-}=\overline{\alpha_{\mathbf{k}'\nu'+}}$, since $\hat{\beta}_{-\mathbf{k}'\nu'-}=\hat{\beta}^\dagger_{\mathbf{k}'\nu'+}$, to show that
\begin{equation}
  \braket{\hat{b}_{\mathbf{k}b+}}(t)=\sum_{\nu\eta}\eta\,(\overline{\mathcal{T}_{\mathbf{k}\nu\eta}})_{b+}\,\alpha_{\mathbf{k}\nu\eta}\,e^{-i\eta E_{\nu\eta}(\mathbf{k})t/\hbar},
\end{equation}
\begin{equation}
  \braket{(\hat{b}_{\mathbf{k}b-})^\dagger}(t)=-\sum_{\nu\eta}\eta\,(\mathcal{T}_{\mathbf{k}\nu\eta})_{b-}\,\overline{\alpha_{\mathbf{k}\nu\eta}}\,e^{+i\eta E_{\nu\eta}(\mathbf{k})t/\hbar}.
\end{equation}
Substituting these into Eq.~(\ref{eq:complex_prec_number}) gives
\begin{equation}
\begin{split}
  z_{\mathbf{r}b}(t)\approx\frac{1}{2}\sqrt{\frac{2S_b}{\mathcal{N}_{\mathrm{c}}}}&\sum_{\mathbf{k}\nu\eta\eta'}\eta\eta'\,a_{\mathbf{k}\nu\eta b\eta'}\\
  &\times e^{i\eta'\mathbf{k}\cdot(\mathbf{r}+\bm{\tau}_b)-i\eta\eta' E_{\nu\eta}(\mathbf{k})t/\hbar},
\end{split}
\end{equation}
with
\begin{equation}
  a_{\mathbf{k}\nu\eta b\eta'}=\begin{cases}(\overline{\mathcal{T}_{\mathbf{k}\nu\eta}})_{b+}\,\alpha_{\mathbf{k}\nu\eta}, & \eta'=+,\\(\mathcal{T}_{\mathbf{k}\nu\eta})_{b-}\,\overline{\alpha_{\mathbf{k}\nu\eta}}, & \eta'=-,\end{cases}
\end{equation}
from which it can be seen that the precession direction depends on the product $\eta\eta'$, as claimed in the main text.

\section{Magnon chirality under U(1) symmetry}
\label{sec:quantization}

When the system possesses U(1) symmetry around the quantization axis, 
\begin{equation} \label{eq:u1_condition}
  \eta\eta's_b = \chi = \pm1
\end{equation}
for every nonzero $(\mathcal{T}_{\mathbf{k}\nu\eta})_{b\eta'}$; then $\chi_{\mathbf{k}\nu\eta} = \chi$ and, using $s_b = \chi\eta\eta'$,
\begin{equation}
  \Delta S^z_{\mathbf{k}\nu\eta} = -\sum_b\sum_{\eta'} \chi\eta\eta' |(\mathcal{T}_{\mathbf{k}\nu\eta})_{b\eta'}|^2.
\end{equation}
But the paranorm of the eigenvectors is $\eta=\sum_b\sum_{\eta'} \eta' |(\mathcal{T}_{\mathbf{k}\nu\eta})_{b\eta'}|^2$, hence $\Delta S^z_{\mathbf{k}\nu\eta} = -\chi$.
The condition Eq.~(\ref{eq:u1_condition}) means that, for a given eigenvector, different `particle' and `hole' sectors are not mixed within either of the spin directions $s_b$.

\end{document}